\documentclass[aps,prd,showpacs,amsmath,10pt,twocolumn,superscriptaddress,floatfix,nofootinbib,notitlepage]{revtex4-2}
\usepackage[utf8]{inputenc}
\usepackage[english]{babel}
\usepackage[dvipsnames]{xcolor}
\usepackage[normalem]{ulem}
\usepackage{multirow}
\usepackage{natbib}
\usepackage{accents}

\usepackage[
colorlinks=true,
linkcolor=blue,
breaklinks=true,
urlcolor=magenta,
citecolor=blue]{hyperref}
\usepackage{footmisc}
\usepackage{bm,color,xcolor,amsfonts,amsmath,amssymb,epsfig,esint,orcidlink}

\usepackage[utf8]{inputenc}
\usepackage{slashed}
\usepackage{amsmath}
\usepackage{amssymb}
\usepackage{gensymb}
\usepackage{color}
\usepackage{hyperref}
\usepackage{xcolor}
\usepackage{slashed}
\usepackage{braket}
\usepackage{bm}
\usepackage{cancel}

\usepackage{indentfirst}
\allowdisplaybreaks

\newcommand{\vep}{{\bm p}}
\newcommand{\be}{\begin{equation}}
\newcommand{\bea}{\begin{eqnarray}}
\newcommand{\ee}{\end{equation}}
\newcommand{\eea}{\end{eqnarray}}

\newcommand{\veS}{{\bm S}}

\newcommand{\alphacc}{\alpha_s^{\bar{c}c}}
\newcommand{\alphabb}{\alpha_s^{\bar{b}b}}

\newcommand{\avgbar}[1]{%
  \mkern 2mu\overline{\mkern-2mu #1\mkern-2mu}\mkern 2mu}

\graphicspath{{Figs.dir/}}

\newcommand{\hiskp}{\affiliation{Helmholtz-Institut f\"ur Strahlen- und Kernphysik, Universit\"at Bonn, D-53115 Bonn, Germany}}

\begin{document}

\title{Doubly heavy tetraquarks in the QCD string model}

\author{Alexey Nefediev\orcidlink{0000-0002-9988-9430}}\email{nefediev@hiskp.uni-bonn.de}
\hiskp

\begin{abstract}
We employ the QCD string model to investigate doubly heavy compact tetraquarks with the quantum numbers $J^P=1^+$. The calculations are made in the diquark--antidiquark picture favoured by lattice calculations. The isoscalar nonstrange doubly bottom tetraquark and its strange partner are found to reside approximately 40--50 MeV below the relevant two-meson thresholds. Other compact doubly heavy tetraquarks are found to appear above the two-meson thresholds.
\end{abstract}

\maketitle


\section{Introduction}

One of the most exciting recent experimental discoveries in hadronic physics is the observation of an extremely narrow doubly charmed hadronic state, located very close to the $D^{*+}D^0$ and $D^{*0}D^+$ thresholds, reported by the LHCb Collaboration in 2021 \cite{LHCb:2021vvq,LHCb:2021auc}.
The three-body $D^0D^0\pi^+$ and $D^0D^+\pi^0$ decay modes, together with the nonzero charge of this state, are consistent only with a minimal quark content of a doubly charmed tetraquark $cc\bar{u}\bar{d}$. Accordingly, it is denoted as $T_{cc}^+(3875)$ (a positively charged tetraquark with two charm quarks) and clearly qualifies as an exotic hadron. Although a molecular state near the $DD^*$ threshold had been theoretically predicted \cite{Janc:2004qn} almost 20 years before the LHCb discovery, the experimental observation sparked extensive discussion within the theoretical community regarding the nature of $T_{cc}^+$ and its possible spin and flavour partners—see, for example, Refs.~\cite{Li:2021zbw,Meng:2021jnw,Agaev:2021vur,Wu:2021kbu,Ling:2021bir,Chen:2021vhg,Dong:2021bvy,Feijoo:2021ppq,Yan:2021wdl,Dai:2021wxi,Weng:2021hje,Xin:2021wcr,Chen:2021kad,Huang:2021urd,Ren:2021dsi,Fleming:2021wmk,Azizi:2021aib,Jin:2021cxj,Hu:2021gdg,Albaladejo:2021vln,Karliner:2021wju,Du:2021zzh}, to mention some of those that appeared shortly after the LHCb publications. It is widely believed that the $T_{cc}^+$ is a very shallow $DD^*$ molecule, in agreement with the expectations of Ref.~\cite{Janc:2004qn}.

A natural question that arose immediately after the discovery of the $T_{cc}^+$ concerns its possible spin and heavy-flavour partners. In particular, the existence of a similar state, $T_{bb}=bb\bar{u}\bar{d}$,
in the spectrum of doubly bottom hadrons remains an open question. Although this state is unlikely to be observed experimentally in the Belle II or LHCb experiments in the foreseeable future, many theoretical and lattice calculations have been carried out to investigate its properties. In Table~\ref{tab:literatureTbb}, we collect the corresponding predictions for the $T_{bb}$ binding energy defined relative to the $BB^*$ threshold. We briefly overview these results below.

Lattice-QCD calculations provide the most direct first-principle evidence for the existence of a bound isoscalar $T_{bb}$ state. The earliest studies in Refs.~\cite{Bicudo:2012qt,Bicudo:2015vta} employed the static-bottom approximation to extract an effective interaction between the heavy quarks and then solve the corresponding Born--Oppenheimer problem. The $T_{bb}$ binding energy was obtained at the level of several dozen MeV. The calculation in Ref.~\cite{Francis:2016hui} switched to nonrelativistic QCD (NRQCD) bottom quarks and a spectroscopy-based analysis to obtain a considerably stronger binding. Reference~\cite{Junnarkar:2018twb}, using NRQCD bottom quarks and overlap valence light quarks, found somewhat more moderate but still substantial binding. Both local tetraquark and nonlocal two-meson interpolators were included together in the L{\"u}scher finite-volume analysis in Ref.~\cite{Leskovec:2019ioa} and the binding energy of order 100~MeV was obtained. A similarly deep state was subsequently reported in Ref.~\cite{Mohanta:2020eed} using NRQCD bottom and highly improved staggered quark (HISQ) action for light quarks.
More recent calculations have generally strengthened the evidence for binding while improving control over systematic effects. In particular, Ref.~\cite{Hudspith:2023loy}, using a nonperturbatively tuned NRQCD setup, obtained a binding scale close to 100~MeV. The authors of Ref.~\cite{Aoki:2023nzp} used the HALQCD potential method and demonstrated a sizeable coupled-channel effect: inclusion of the $B^*B^*$ channel substantially reduces (from 155 to 83~MeV; see Table~\ref{tab:literatureTbb}) the binding relative to an elastic $BB^*$ treatment. The calculations in Refs.~\cite{Alexandrou:2024iwi,Colquhoun:2024jzh}, using sophisticated correlation matrices and improved treatment of lattice systematics, again supported binding of order 100~MeV. The authors of Ref.~\cite{Tripathy:2025vao} further reinforced this picture employing combined NRQCD bottom quarks, several lattice spacings and volumes, a L{\"u}scher analysis, as well as chiral and continuum extrapolations.
In the meantime, in Ref.~\cite{Nagatsuka:2025szy}, using twisted boundary conditions and a finite-volume scattering analysis,
an extremely shallow near-threshold state is reported after extrapolation to the physical point. The authors of Ref.~\cite{Vujmilovic:2025czt}, while primarily studying the $T_{bb}$ electromagnetic structure, obtained a clearly bound state with the binding energy around 60~MeV. In Ref.~\cite{Hoffmann:2026mcz}, relativistic heavy-quark (RHQ) and NRQCD treatments are compared and mutually consistent (76 and 74~MeV, respectively; see Table~\ref{tab:literatureTbb}) results for the binding energy are obtained. Thus, while lattice calculations overwhelmingly favour a bound $T_{bb}$, the precise extracted binding energy remains sensitive to the details of calculations such as the heavy-quark formulation, operator basis, coupled channels, and finite-volume analysis.

Various phenomenological approaches have also predicted a stable $T_{bb}$ for several decades, but with a considerably larger spread. Early few-body and potential-model calculations in Refs.~\cite{Carlson:1987hh,SilvestreBrac:1993ss,Brink:1998as} generally produced moderate binding, already close in scale to the modern lattice results. Chiral constituent quark calculations in Refs.~\cite{Vijande:2003ki,Vijande:2006jf} and the analysis of Ref.~\cite{Janc:2004qn} tended to predict stronger binding. The relativistic quark model of Ref.~\cite{Ebert:2007rn}, in contrast, gave a result close to the modern lattice scale, whereas the chiral SU(3) calculation of Ref.~\cite{Zhang:2007mu} predicted a relatively shallow state.
Calculations based primarily on chromomagnetic interactions also favour a stable $T_{bb}$, although rather different binding scales emerge. For example, the diquark model of Ref.~\cite{Lee:2009rt}, the chromomagnetic analysis of Ref.~\cite{Luo:2017eub}, and the heavy-diquark-symmetry treatment of Ref.~\cite{Cheng:2020wxa} all predict moderate binding, close to the characteristic scale of modern lattice calculations. However, more recent improved chromomagnetic models in Refs.~\cite{Guo:2021yws,Liu:2023vrk} predict a much more deeply bound state.

Following the discovery of the doubly charmed baryon, heavy-quark symmetry became a strong tool for constraining doubly heavy tetraquarks. Then the authors of Ref.~\cite{Karliner:2017qjm} predicted a rather strong $T_{bb}$ binding, while Ref.~\cite{Eichten:2017ffp} reports a more moderate result. Subsequent calculations employing constituent quarks, heavy hadron symmetry, chiral diquark, soliton, and diquark--antidiquark models continued to support a bound state, but with the predictions ranging from a shallow state to a deeply bound one with the binding energy of several hundred MeV \cite{Park:2018wjk,Braaten:2020nwp,Tan:2020ldi,Meng:2020knc,Kim:2022mpa,Praszalowicz:2022sqx,Wu:2022gie,Song:2023izj,Meng:2023jqk}.

Sum rule calculations, as yet another nonperturbative approach to QCD, provide a complementary description based on tetraquark interpolating currents and the operator product expansion. In particular, Ref.~\cite{Navarra:2007yw} obtained a deeply bound state but with a very large uncertainty in its binding energy. Work~\cite{Wang:2017uld} found a considerably more moderate binding, but again with the uncertainty comparable to the central value of the binding energy. The mass estimate of Ref.~\cite{Agaev:2018khe} corresponds to a very deeply bound state. The large spread in the predictions of the method reflects their sensitivity to the choice of the interpolating current, Borel window, continuum threshold, and OPE truncation.

Hadronic effective field theories (EFTs) focus on the low-energy interaction between $B^{(*)}$ mesons and typically tend to favour near-threshold states that can be naturally interpreted as hadronic molecules. For instance, Ref.~\cite{Wang:2018atz}, using chiral EFT, predicts shallow binding. The analysis of Ref.~\cite{Liu:2019stu}, employing one-boson exchange interaction and heavy quark symmetry, also yields from shallow to moderate binding, while the coupled-channel calculation of Ref.~\cite{Dai:2022ulk} again predicts a fairly near-threshold state. In contrast, Ref.~\cite{Brambilla:2024imu} reports substantially stronger binding, comparable in scale to the main lattice cluster.

\begin{figure}
\centering
\includegraphics[width=0.99\linewidth]{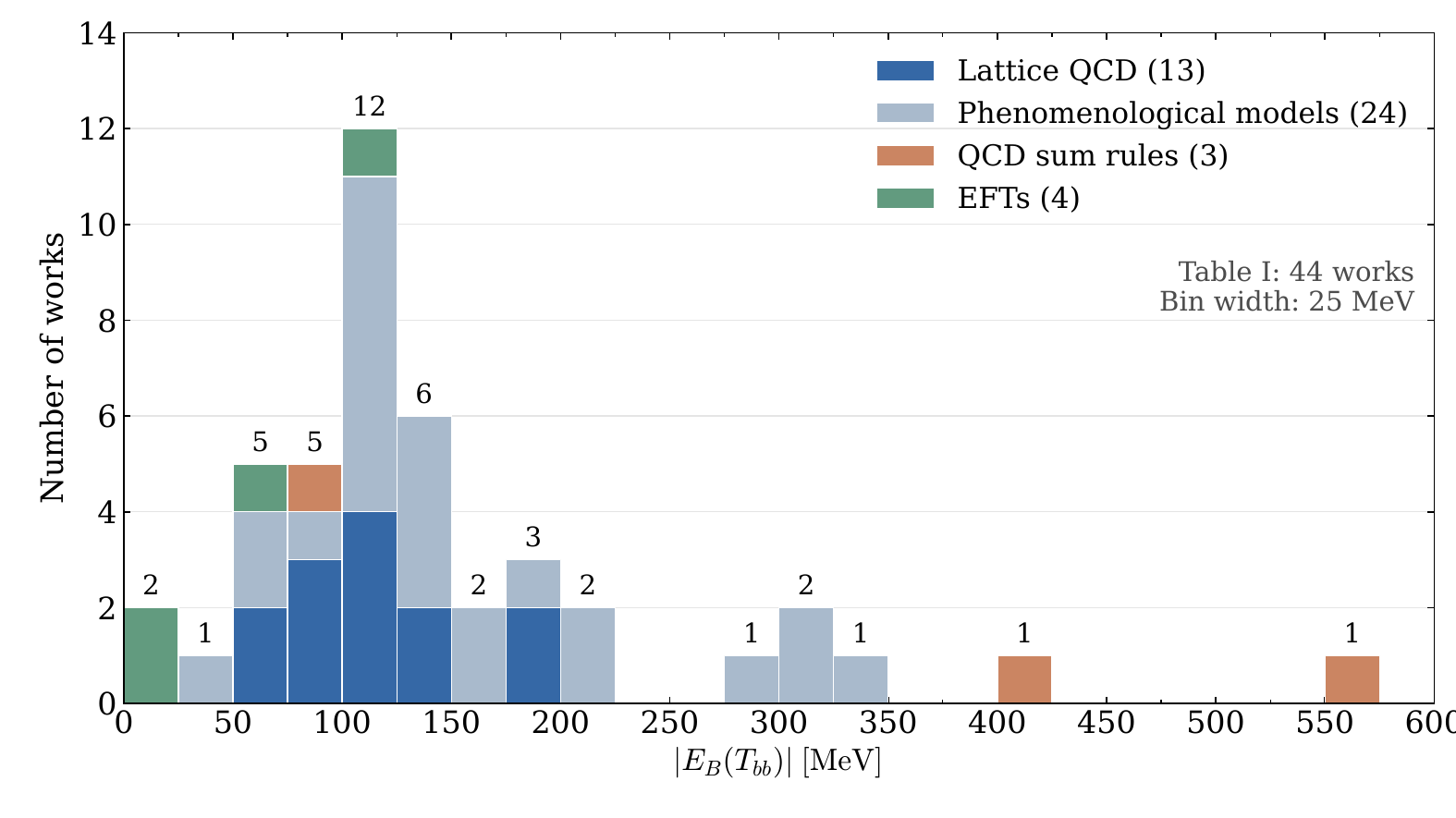}
\caption{Visualisation of the results for the $T_{bb}$ binding energy relative to the $BB^*$ threshold collected in Table~\ref{tab:literatureTbb}. See the main text for the discussion and the caption of Table~\ref{tab:literatureTbb} for further details and disclaimers.}
\label{fig:distribution}
\end{figure}

Overall, various approaches applied to the $T_{bb}$ generally agree that this tetraquark is expected to be a bound state below the $BB^*$ threshold. However, the situation with the nature and properties of this expected state is far from resolved since its predicted binding energy has a huge spread. It
ranges from as small values as roughly 10-20 MeV, as found in Refs.~\cite{Wang:2018atz,Dai:2022ulk}, to around 300 MeV in Refs.~\cite{Guo:2021yws,Liu:2023vrk}, and even approximately 570 MeV in Ref.~\cite{Agaev:2018khe}.
Many of the quoted calculations place the $T_{bb}$ roughly 100 MeV below the $BB^*$ threshold, consistent with a compact tetraquark interpretation; see, for example, Refs.~\cite{Lee:2009rt,Cheng:2020wxa,Zhang:2025wmr,Prelovsek:2025vbr}. In Fig.~\ref{fig:distribution}, the uncertain situation with the predictions for the $T_{bb}$ binding energy is visualised as based on the results quoted in Table~\ref{tab:literatureTbb}. From this histogram, the mean value of the $T_{bb}$ binding energy $E_B$
and its spread between the works are
\be
\begin{split}
&\avgbar{\rule{0pt}{1.8ex}E}_B=\frac{1}{N}\sum_{n=1}^N E_B^{(n)}\approx -149~\mbox{MeV},\\
&\Delta E_B=\sqrt{\frac{\sum_{n=1}^N\left(E_B^{(n)}-\avgbar{\rule{0pt}{1.8ex}E}_B\right)^2}{N-1}}\approx 106~\mbox{MeV},
\end{split}
\ee
where $N=44$ is the number of the analysed results from those cited in Table~\ref{tab:literatureTbb}. In particular, we used the coupled-channel result of 83~MeV from Ref.~\cite{Aoki:2023nzp} and the RHQ result of 76~MeV from Ref.~\cite{Hoffmann:2026mcz}. The order-of-magnitude estimates of Ref.~\cite{Nagatsuka:2025szy} were excluded.

In this work, we investigate the $T_{bb}$, as a compact tetraquark, in the QCD string model for hadrons. The model has a long history and has previously been applied to quark--antiquark mesons \cite{Dubin:1993fk,Dubin:1994aw,Dubin:1994vn,Buisseret:2004xn}, three-quark baryons \cite{Kalashnikova:1995kb,Kalashnikova:1996px}, as well as exotic configurations such as hybrids \cite{Kalashnikova:1995zw,Kalashnikova:1995qm,Kalashnikova:2000dz,Kalashnikova:2002tg,Kalashnikova:2008qr}, gluelumps \cite{Simonov:2000ky}, glueballs \cite{Kaidalov:1999de,Kaidalov:1999yd,Kaidalov:2005kz,Mathieu:2008me}, and compact tetraquarks~\cite{Nefediev:2021pww}, with only few representative references cited here. For the parameters of the model we use the values previously fixed in Ref.~\cite{Kalashnikova:2016bta} and listed in Table~\ref{tab:param}.

The paper is organised as follows. In Sect.~\ref{sec:string}, we provide necessary details of the QCD string model and discuss the profile of the string in the studied tetraquarks. In Sect.~\ref{sec:T}, we calculate the masses and energies relative to the positions of the relevant two-meson thresholds for several selected doubly heavy tetraquarks. Then we discuss the results just obtained. We conclude in Sect.~\ref{sec:conclusions}.

\begin{table*}[t!]
\caption{A representative set of predictions for the absolute value (to comply with the definition in Eq.~\eqref{EB} below, all quoted values should be taken with the minus sign) of the $T_{bb}$ binding energy (in MeV) relative to the $BB^*$ threshold using the threshold convention of each original calculation. Lattice-QCD results marked with asterisk are quoted at the physical light-quark (pion) mass point, either from a physical-mass ensemble or after an extrapolation to the physical pion mass. If the $T_{bb}$ mass is quoted in the cited work, the binding energy is deduced from it by subtracting the $BB^*$ threshold mass (either quoted explicitly in the cited work or the physical one otherwise). Asymmetric uncertainties provided in the original works are averaged and, if several uncertainties are given, they are summed in quadrature. The two results quoted for Ref.~\cite{Nagatsuka:2025szy} correspond to two levels, shallow and deeply bound, discussed in the cited work; the shallow level may represent an additional bound state rather than the ground state; the deeper level is a tentative signal obtained at an unphysical pion mass. The value quoted for Ref.~\cite{Carlson:1987hh} is given relative to the two-$B$-meson threshold specified in the original work. The quoted result of Ref.~\cite{Brambilla:2024imu} obtained in the Born--Oppenheimer EFT framework is given relative to the spin-isospin averaged $BB$ threshold.
}
\label{tab:literatureTbb}
\centering
\renewcommand{\arraystretch}{1.20}
\tabcolsep=1pt
\begin{ruledtabular}
\begin{tabular}{@{}*{14}{c}}

\multicolumn{14}{c}{Lattice QCD} \\

\cite{Bicudo:2012qt} &
\cite{Bicudo:2015vta} &
\cite{Francis:2016hui} &
\cite{Junnarkar:2018twb} &
\cite{Leskovec:2019ioa} &
\cite{Mohanta:2020eed} &
\cite{Hudspith:2023loy} &
\cite{Aoki:2023nzp} &
\cite{Alexandrou:2024iwi} &
\cite{Colquhoun:2024jzh} &
\cite{Tripathy:2025vao} &
\cite{Nagatsuka:2025szy} &
\cite{Vujmilovic:2025czt} &
\cite{Hoffmann:2026mcz} \\

$57(19)$ &
$90(44)$ &
$189(10)^{*}$ &
$143(34)^{*}$ &
$128(26)^{*}$ &
$189(18)$ &
$112(13)^{*}$ &
$155(26)^{*}$ &
$100(45)^{*}$ &
$115(17)^{*}$ &
$116(33)^{*}$ &
$O(0.1)^*$ &
$64(10)$ &
$76(23)^{*}$ \\

& & & & & & &
$83.0(22.4)^*$ &
& & & $O(100)$ & &
$74(20)^{*}$ \\

\hline

\multicolumn{14}{c}{Phenomenological approaches (quark models, symmetry-based models, chromomagnetic models)} \\

\cite{Carlson:1987hh} &
\cite{SilvestreBrac:1993ss} &
\cite{Brink:1998as} &
\cite{Vijande:2003ki} &
\cite{Janc:2004qn} &
\cite{Vijande:2006jf} &
\cite{Ebert:2007rn} &
\cite{Zhang:2007mu} &
\cite{Karliner:2017qjm} &
\cite{Eichten:2017ffp} &
\cite{Park:2018wjk} &
\cite{Braaten:2020nwp} &
\cite{Tan:2020ldi} &
\cite{Meng:2020knc} \\

$70$ &
$131$ &
$98.9$ &
$341$ &
$140.2$ &
$178$ &
$102$ &
$32$ &
$215(12)$ &
$121$ &
$121$ &
$133(25)$ &
$317.6$ &
$173$ \\[2pt]

\cite{Kim:2022mpa} &
\cite{Praszalowicz:2022sqx} &
\cite{Wu:2022gie} &
\cite{Song:2023izj} &
\cite{Meng:2023jqk} &
\cite{Lee:2009rt} &
\cite{Luo:2017eub} &
\cite{Cheng:2020wxa} &
\cite{Guo:2021yws} &
\cite{Liu:2023vrk} &
& & & \\

$115$ &
$134$ &
$208.2(7.6)$ &
$74$ &
$151.6$ &
$124.3$ &
$121$ &
$116$ &
$293.1$ &
$305.9$ &
& & & \\

\hline

\multicolumn{3}{c}{QCD sum rules} &
&
\multicolumn{4}{c}{EFTs} &
\multicolumn{6}{c}{} \\

\cite{Navarra:2007yw} &
\cite{Wang:2017uld} &
\cite{Agaev:2018khe} &
&
\cite{Wang:2018atz} &
\cite{Liu:2019stu} &
\cite{Dai:2022ulk} &
\cite{Brambilla:2024imu} &
& & & & & \\

$406(300)$ &
$84(80)$ &
$569(260)$ &
&
$12.6(11.1)$ &
$58(50)$ &
21 &
116 &
& & & & &
\end{tabular}
\end{ruledtabular}
\end{table*}

\begin{table*}[t]
\caption{Parameters of the model (with the exception of $m_s$) adopted from the earlier analysis of ordinary heavy-light and heavy-heavy mesons in Ref.~\cite{Kalashnikova:2016bta}. For the strange quark, we adopt the PDG value $\overline m_s^{\,\overline{\mathrm{MS}}}(2\,\mathrm{GeV})$ \cite{ParticleDataGroup:2026mpi} as the input mass parameter.}\label{tab:param}
\begin{center}
\begin{ruledtabular}
\begin{tabular}{lccccccc}
Parameter&$m_l$ ($l=u,d$), MeV & $m_s$, MeV &$m_c$, GeV&$m_b$, GeV&$\sigma_f$, GeV$^2$ &$\alphacc$&$\alphabb$\\
\hline
Value & 3.6&92.9&1.67&4.78&0.16 &0.54&0.42
\end{tabular}
\end{ruledtabular}
\end{center}
\end{table*}

\section{QCD string in a compact doubly heavy tetraquark}
\label{sec:string}


The origins of the QCD string model can be traced down to the Field Correlators Method in QCD---see Ref.~\cite{DiGiacomo:2000irz} for a comprehensive review. The key object is the gauge invariant wave function of the studied  multiquark system. In the simplest case of a quark--antiquark meson, such a wave function takes the form
\be
\Psi_{\bar{q}q}(x,y) =\psi^{\alpha}(x)\Phi^{\beta}_{\alpha}(x,y)\bar{\psi}_{\beta}(y),
\label{mesonwf}
\ee
where $\psi$'s are the quark and antiquark fields and gauge invariance is guaranteed by the parallel transporter (or Wilson line),
\be
\Phi^{\beta}_{\alpha}(x,y)=\left(P\;{\rm exp}\;ig\int_x^y B_{\mu}dz_{\mu}\right)^{\beta}_{\alpha},\quad B_\mu=B_\mu^at^a,
\label{partransp}
\ee
with $g$ the strong gauge coupling, $t^a$ the generators of the SU(3) colour group, and the integral from the nonperturbative background gluonic field $B_\mu$ taken along a path connecting the endpoints $x$ and $y$.  Symbol $P$ indicates the ordering of noncommuting matrices along this path. Then the Euclidean Green function of the meson in the external field $B$,
\be
G(x',y'|x,y)=\braket{\Psi_{\bar{q}q}(x',y')\Psi_{\bar{q}q}^\dagger(x,y)}_B,
\ee
admits a simple and physically transparent representation \cite{Dubin:1993fk,Dubin:1994aw,Dubin:1994vn} in terms of the quark kinetic terms supplied with the string-type interaction provided by the area law for the Wilson loop average,
\be
\braket{W(C)}_B\propto e^{-\sigma_f S}.
\ee
Here the parameter $\sigma_f$ is conventionally referred to as the string tension in the fundamental representation, the closed contour $C$ consists of the two quark trajectories and the two links connecting the quark and the antiquark at the initial and final moments of time, and $S$ is the area of the minimal surface bounded by the contour $C$. For slow quarks, the requirement of the minimal surface is equivalent to the requirement of a minimal length of the string
between quarks, which is provided by a straight line. Further details of the formalism can be found in the lecture notes in Ref.~\cite{Simonov:1999qj}.

\begin{figure}
\centering
\includegraphics[width=0.5\linewidth]{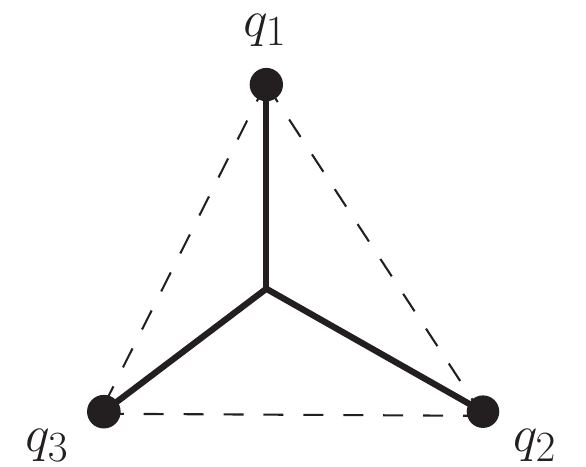}
\caption{The Mercedes-type (Y-shape) profile of the QCD string in the baryon with the string junction placed at the Torricelli point. The angles between the segments of the string are all equal 120$^\circ$ to minimise the total length of the string.}
\label{fig:baryon}
\end{figure}

The situation becomes more intricate for multiquark hadrons. In particular, the gauge invariant wave function of a three-quark baryon takes the form
\be
\begin{split}
&\Psi_{qqq}(x_1,x_2,x_3;x_0)
=\varepsilon_{\alpha'\beta'\gamma'}\left[\psi^{\alpha}(x_1)\Phi^{\alpha'}_{\alpha}(x_1,x_0)\right]\\
&\hspace*{0.1\linewidth}\times\left[\psi^{\beta}(x_2)\Phi^{\beta'}_{\beta}(x_2,x_0)\right]\left[\psi^{\gamma}(x_3)\Phi^{\gamma'}_{\gamma}
(x_3,x_0)\right],
\end{split}
\label{baryonwf}
\ee
where $\psi$'s represent the quarks, $\Phi$'s are the Wilson lines in Eq.~\eqref{partransp} connecting the quark positions with some point $x_0$ known as the string junction, and $\varepsilon_{\alpha'\beta'\gamma'}$ is the totally antisymmetric Levi--Civita tensor on the SU(3) colour group. Proceeding along the same line as for the quark--antiquark meson above, one again arrives at the nonperturbative interaction provided by the minimal surface that, however, takes a less trivial shape than in the meson. Indeed, for slow quarks, confinement reduces to a
linear potential acting between the constituents, and the assumption of the minimal area of the string world surface implies that the sum of the distances between the junction and the quarks is
minimal. Then the problem reduces to establishing the position of one Steiner point inside of the triangle formed by the three quarks in the baryon. In geometry, Steiner points are additional points introduced into a network connecting a given set of points in order to minimise the total length of the network. In the Euclidean Steiner tree problem, they typically occur where three network links meet at the angles of 120$^\circ$. In a triangle, this point is also known as the Torricelli point. If all angles in the triangle are less than 120$^\circ$, this point appears inside of the triangle. If one of the angles in the triangle exceeds 120$^\circ$, the Torricelli point is attracted to this vertex.
The former case results in the Mercedes-type (or Y-shape) string in the baryon \cite{Artru:1974zn}, as depicted in Fig.~\ref{fig:baryon}. Excitations of the baryon associated with the proper motions of the string junction were studied in Refs.~\cite{Kalashnikova:1995kb,Kalashnikova:1996px}.

\begin{figure}
\centering
\includegraphics[width=0.35\linewidth]{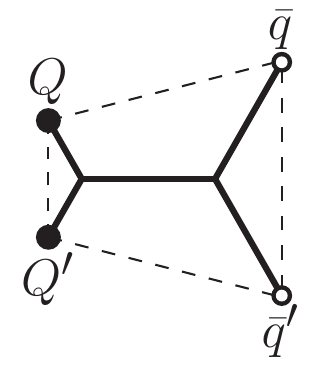}
\hspace*{0.15\linewidth}
\includegraphics[width=0.36\linewidth]{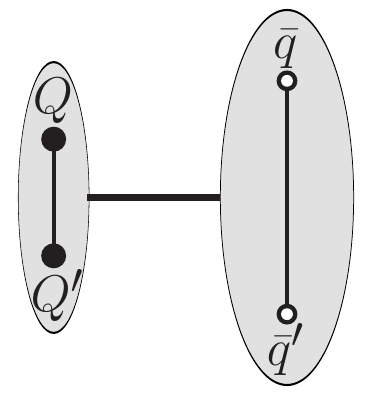}
\caption{Left panel: The double-Y-type profile of the string in the compact tetraquark, with the angles between the segments of the string (with the string tension $\sigma_f$) all equal 120$^\circ$ to minimise the total length of the string. Right panel: An effective representation for the compact tetraquark in the left panel as a diquark--antidiquark system; the string tension $\sigma_f$ is used for the string segment connecting the diquarks, while a reduced effective string tension $\frac34\sigma_f$ is employed within both diquarks---see Eqs.~\eqref{sigma} and \eqref{tildesigma} and the discussion in the text.}
\label{fig:4q}
\end{figure}

Considerations above applied to a compact tetraquark system straightforwardly lead to a double-Mercedes-type (alternatively, double-Y or butterfly) string shape with two Steiner points (string junctions) located between the quarks to provide the minimal total length of the string. Such string profile has strong support in lattice-QCD calculations---see, for example, Refs.~\cite{Alexandrou:2004ak,Okiharu:2004ia,Okiharu:2004ve,Cardoso:2011fq,Cardoso:2012uka}. The string profile relevant for a $QQ\bar{q}\bar{q}$ compact tetraquark is depicted in the first scheme in Fig.~\ref{fig:4q}. If the separation between the two string junctions vanishes, the connected double-Y configuration degenerates into an X-shaped configuration, while string recombination can favour a two-meson configuration~\cite{Cardoso:2011fq,Okiharu:2004ve}.

Importantly, for multiquark systems, starting from four-quark configurations, the number of independent colour structures contributing to the hadron’s wave function exceeds one. This poses challenges for constituent quark models, including the QCD string model, which can describe individual multiquark configurations but are not well suited to account for their mixing. Meanwhile, in a recent work in Ref.~\cite{Vujmilovic:2025czt}, the internal structure of the $T_{bb}$ state was probed through its electromagnetic form factors and the results obtained provide evidence in favour of $T_{bb}$ consisting of a compact heavy diquark $(bb)$ in a colour-antitriplet state with spin 1 and a light antidiquark $(\bar{u}\bar{d})$ in a colour-triplet state with spin 0. These insights provide useful input for the QCD string model and allow one to proceed to a simplified string picture of the $T_{bb}$ as depicted in the second scheme in Fig.~\ref{fig:4q}. Namely, the problem can be split into three subtasks:
(i) evaluation of the $QQ$-diquark mass, (ii) evaluation of the $\bar{q}\bar{q}$-antidiquark mass, and (iii) evaluation of the tetraquark mass. All three subtasks can be performed employing the same master Schr{\"o}dinger equation as will be explained below.


The adopted diquark--antidiquark picture deserves a comment on the interaction within the diquarks and between the diquark and antidiquark. In both cases, the interaction is chosen in the Cornell form,
\be
V(r)=\sigma r-\frac{\gamma}{r},
\label{Vr}
\ee
where
\be
\sigma=c\sigma_f,\qquad \gamma=C\alpha_s,
\label{cC}
\ee
and the factors $c$ and $C$ need to be established.
It is straightforward for the Coulomb term since,
in SU(3)$_c$, the colour factor for one-gluon exchange between two coloured objects in representations $R_1$ and $R_2$ forming a composite object in representation
$R$ is given by
\be
C=\frac{1}{2}\big[C_2(R_1)+C_2(R_2)-C_2(R)\big],
\ee
where $C_2$ is the quadratic Casimir operator. Then, since $C_2(\mathbf{3})=C_2(\bar{\mathbf{3}})=4/3$ and $C_2(\mathbf{1}) = 0$, the Coulomb interaction carries a colour factor of 4/3 for a
colour-singlet $q\bar{q}$ pair ($\mathbf{3} \otimes \bar{\mathbf{3}} \to \mathbf{1}$) and 2/3 for a colour-antitriplet $qq$ diquark ($\mathbf{3} \otimes \mathbf{3} \to \bar{\mathbf{3}}$). The situation is more subtle for the confining interaction. It is argued in Ref.~\cite{Silvestre-Brac:2003ybk} that replacing the full baryonic Y-shaped potential by simpler effective interactions can require a corresponding adjustment of the string tension. In some works, an extreme case of $c=1$ is studied nevertheless as a possibility \cite{Maiani:2019cwl,Grinstein:2024rcu}, although values $c<1$ are also considered in the cited works as an alternative. Some relativistic quark models assume that the above factor given by the ratio of the two colour factors applies to the whole interaction potential, including its confining part, $V_{qq}=V_{q\bar q}/2$, which corresponds to $c=1/2$ \cite{Ebert:2007rn}. Simple geometrical arguments based on the Y-shaped string configuration lead to $c=\sqrt{3}/2$ \cite{Alexandrou:2006cq,Nefediev:2021pww}.
Thus reduced tensions are commonly adopted in phenomenological diquark models. Here we use
\be
c=\frac34,
\label{c}
\ee
that lies in the middle of the interval $[0.5,1.0]$ typically adopted for $c$'s, and justify this choice by a simple test
calculation. Namely, we consider the ground state of an equal-mass $QQQ$ baryon formed by the confining Y-shaped string and compute its energy (i) directly for the minimum-length Y string prescription and (ii) in the quark--diquark prescription with a reduced tension within the diquark as given in Eq.~\eqref{c}.

For the direct computation, the variational test wave function of the baryon is chosen in a symmetric Gaussian form,
\be
\Psi_{QQQ}=\left(\frac{4w^2}{3\pi^2}\right)^{3/4}
\exp\left[-\frac{1}{3}w
\left(r_{12}^2+r_{23}^2+r_{31}^2\right)\right],
\label{PsiQQQ}
\ee
with $w$ the dimensionful variational parameter and $\bm r_{ij}=\bm r_i-\bm r_j$. In terms of the Jacobi coordinates,
\be
\bm r=\bm r_1-\bm r_2,
\quad
\bm\rho=\bm r_3-\frac{\bm r_1+\bm r_2}{2},
\label{Jacobi}
\ee
one finds that
\be
r_{12}^2+r_{23}^2+r_{31}^2=\frac32\left(r^2+\frac43\rho^2\right),
\ee
and the wave function in Eq.~\eqref{PsiQQQ} is normalised as
\be
\int d^3r\,d^3\rho\,
\left|\Psi_{QQQ}(\bm r,\bm\rho;w)\right|^2=1.
\ee
Then, for the string tension and quark masses quoted in Table~\ref{tab:param} one finds
\be
\begin{split}
&M_Y(ccc)=6.023~\mbox{GeV},\\\
&M_Y(bbb)=15.059~\mbox{GeV}.
\end{split}
\label{Ms1}
\ee

For the alternative calculation in the quark--diquark picture we choose the universal test wave function in the form,
\be
\Psi(\bm r;w)=\left(\frac{w}{\pi}\right)^{3/4}e^{-\frac12w r^2},\quad \int d^3r\,|\Psi(\bm r)|^2=1,
\label{GaussPsi}
\ee
so the normalised test wave function of the baryon is
\be
\Psi_{(QQ)Q}(\bm r,\bm\rho;w,w')=
\Psi({\bm r};w)\Psi({\bm\rho};w'),
\ee
where we again used the Jacobi coordinates in Eq.~\eqref{Jacobi}. Now, the energy of the diquark is evaluated for the string tension multiplied by the factor in Eq.~\eqref{c}, while for the quark--diquark system this factor equals unity. Finally, the resulting energy is minimised with respect to both variational parameters $w$ and $w'$ sequentially, first in $w$ within the diquark and then in $w'$ for the quark--diquark motion.
The masses of the baryons that arise in this case for the same set of parameters in Table~\ref{tab:param} read
\be
\begin{split}
&M_Y[(cc)c]=6.004~\mbox{GeV},\\\
&M_Y[(bb)b]=15.048~\mbox{GeV}.
\end{split}
\label{Ms2}
\ee
The corresponding excitation energies, $M_{QQQ}-3m_Q$,
differ by 1.8\% (for $Q=c$)  and 1.5\% (for $Q=b$) from the respective energies obtained from the masses in Eq.~\eqref{Ms1} found in the direct Y-string calculation. We therefore adopt the factor in Eq.~\eqref{c} and extend it to all diquarks, including light quarks, as a model assumption.

Thus, summarising the discussion above, for mesons and colour-singlet diquark--antidiquark motion we take
\be
\sigma=\sigma_f,\qquad\gamma=\frac43\alpha_s,
\label{sigma}
\ee
whereas in (anti)diquarks we use
\be
\sigma=\frac34\sigma_f,\qquad\gamma=\frac23\alpha_s.
\label{tildesigma}
\ee

\section{Predictions for doubly heavy tetraquarks}
\label{sec:T}

\subsection{The master Schr{\"o}dinger equation}
\label{sec:Sch}

Consider a two-body Hamiltonian,
\be
H=\sqrt{\vep^2+m_1^2}+\sqrt{\vep^2+m_2^2}+V(r),
\label{H}
\ee
with the potential $V(r)$ provided in Eq.~\eqref{Vr}.
Introducing einbein fields \cite{Brink:1976uf,Simonov:1989fd} gives
\be
\sqrt{\vep^2+m_i^2}\ \Longrightarrow\quad
 \frac{\mu_i}{2}+\frac{\vep^2+m_i^2}{2\mu_i},
\label{m1mu1}
\ee
and hence
\be
H(\mu_1,\mu_2)=\sum_{i=1}^2\left(\frac{\mu_i}{2}+\frac{m_i^2}{2\mu_i}\right)
 +\frac{\vep^2}{2\mu}+V(r),
\label{Hmus}
\ee
with $\mu=\mu_1\mu_2/(\mu_1+\mu_2)$. This way the intrinsically relativistic dynamics of the system at hand is reduced to a formally nonrelativistic one. The original form of dynamics is restored by taking extrema in both $\mu$'s, the latter interpreted as effective quark masses. It has to be noted, however, that a self-consistent treatment of the einbeins implies that they are introduced in the Lagrangian, and the separation of the centre-of-mass motion is performed after that. Then it is easy to see that the Lagrangian depends not only on the reduced einbein $\mu$ defined above but also on its time derivative $\dot{\mu}$, thus making $\mu$ a full-fledged dynamical degree of freedom of the physical system, so the corresponding conjugate momentum appears in the Hamiltonian. In addition, the system acquires constraints that mix coordinates and einbeins and whose particular form depends on the choice of the proper time \cite{Dirac:1949cp}. Then canonical quantisation of the system can be performed following the famous Dirac approach \cite{Dirac:1964Lectures}. A pedagogical introduction to the relativistic quantum mechanics in the einbein field formalism can be found in Ref.~\cite{Kalashnikova:1996pu}, and for application of this approach to the string dynamics in two and four dimensions see, for example, Refs.~\cite{Kalashnikova:1997cs,Kalashnikova:1997jg}. Alternatively, the einbein fields introduced directly in the Hamiltonian allow one to avoid the involved algebra of constraints, but then the resulting approach becomes approximate and should be regarded as a variety of the variational one.

\begin{figure}
\centering
\includegraphics[width=0.99\linewidth]{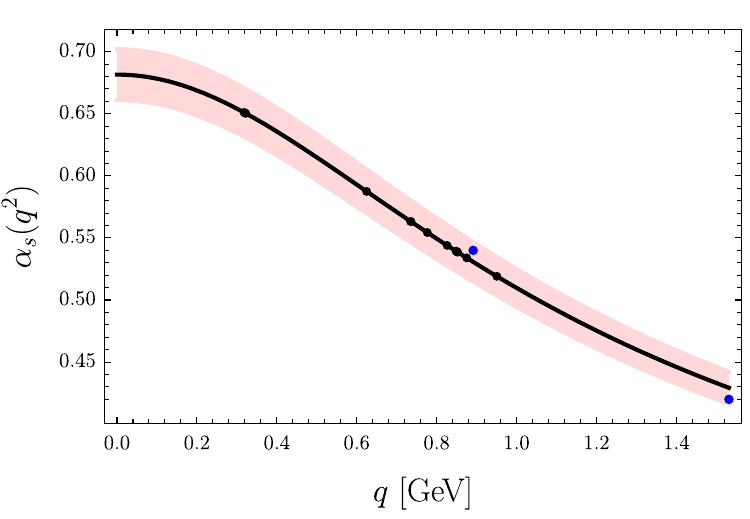}
\caption{Behaviour of $\alpha_s$ as function of the scale $q$ defined in Eq.~\eqref{alphaSrun}. The two blue points correspond to the values $\alphacc$ and $\alphabb$ in Table~\ref{tab:param}. The red band introduced to reach both blue points
shows 3\% deviation from the black solid curve and is used to estimate a model uncertainty in Subsect.~\ref{sec:err}. The black dots show the values of the scale $q$ and the corresponding values of $\alpha_s$ for the systems relevant for this study and listed in Tables~\ref{tab:hl}, \ref{tab:tetra}, and \ref{tab:res}.}
\label{fig:alphaS}
\end{figure}

The spectrum of the Hamiltonian in Eq.~\eqref{Hmus} can be obtained using a canonical variational method. Then, since only ground states with zero orbital angular momentum are considered in this analysis, the test wave function is again taken in the universal form of $\Psi({\bm r};w)$ in Eq.~\eqref{GaussPsi}. The relevant Gaussian averages  read
\be
q^2\equiv \braket{\vep^2}=\frac32w,\quad
\braket{r}=\frac2{\sqrt{\pi w}},\quad
\braket{r^{-1}}=2\sqrt{\frac w\pi},
\label{q}
\ee
and the extrema in both einbeins can now be taken explicitly, yielding
\be
\mu_i(w)=\sqrt{m_i^2+\tfrac32w},\quad i=1,2.
\label{mu12}
\ee
Then one readily arrives at the mass of the ground state,
\be
M_0(w)=\sum_{i=1}^2\sqrt{m_i^2+\tfrac32w}
 +\frac{2\sigma}{\sqrt{\pi w}}
-2 \gamma\sqrt{\frac w\pi},
\label{E0w}
\ee
that should be minimised with respect to the Gaussian variational parameter $w$. However, to proceed with the minimisation, one needs to take into account the dependence $\gamma(w)$ that stems from the relation between $\gamma$ and $\alpha_s$ in Eq.~\eqref{sigma} or Eq.~\eqref{tildesigma} and the running law of $\alpha_s$ with the momentum scale $q(w)$ defined in Eq.~\eqref{q}.
For running $\alpha_s$ we adopt the expression \cite{Simonov:2010gb}
\be
\alpha_s(q^2)=4\pi\left(b_0 \log\frac{q^2+2\pi\sigma_f}{\Lambda^2}\right)^{-1},
\label{alphaSrun}
\ee
where
\be
b_0=\frac13(11N_c-2n_f).
\ee
We take the number of fundamental colours to be $N_c=3$ and, expecting the typical momentum scale $q$ not to exceed values around $m_c=1.67$~GeV (see Table~\ref{tab:param}), set the number of active quark flavours, for which $m_q\lesssim q$, equal to $n_f=3$ ($u$, $d$, and $s$ quarks). The values of $q$ obtained in the actual calculations (see below) are listed in Tables~\ref{tab:hl}, \ref{tab:tetra}, \ref{tab:res} and provide \emph{a posteriori} justification for this choice. Then one has $b_0=9$. The nonperturbative scale is fixed to
$\Lambda=360$~\mbox{MeV}, motivated by the application of the formula in Eq.~\eqref{alphaSrun} to the generic $\bar{c}c$ and $\bar{b}b$ quarkonia. Then, using the values of the parameters quoted in Table~\ref{tab:param}, it is straightforward to employ the test function in Eq.~\eqref{GaussPsi} and the definition in Eq.~\eqref{q} to find the ground-states momenta
\be
q_{\bar{c}c}=891~\mbox{MeV},\quad
q_{\bar{b}b}=1531~\mbox{MeV}
\label{bluedots}
\ee
that correspond to the strong coupling constants $\alphacc$ and $\alphabb$ also quoted in Table~\ref{tab:param}. The pairs $(q_{\bar{c}c},\alphacc)$ and $(q_{\bar{b}b},\alphabb)$ are shown as blue dots in Fig.~\ref{fig:alphaS}. The above choice of $\Lambda$ guarantees that the function $\alpha_s(q^2)$ in Eq.~\eqref{alphaSrun} (shown by the black curve in Fig.~\ref{fig:alphaS}) equally deviates from the two above blue dots, that is,
\be
\alpha_s(q_{c\bar c}^2)-\alphacc=
\alphabb-\alpha_s(q_{b\bar b}^2).
\ee
We note that the momenta in Eq.~\eqref{bluedots} were obtained for particular fixed values of the strong coupling constant $\alpha_s$ quoted in Table~\ref{tab:param} thus avoiding a self-consistent procedure described above. This fixed-coupling calibration is adopted as a simple phenomenological prescription.

Now, when the dependence $\gamma(w)$ is determined, the function $M_0(w)$ in Eq.~\eqref{E0w} can be numerically minimised with respect to $w$. Below we assume that the extremal value $w_0$ is determined.

If both interacting particles in Eq.~\eqref{H} have spins $\frac12$ (two quarks in a diquark or the quark and antiquark in a heavy--light meson), $M_0(w_0)$ should be supplied with a perturbative (that is, evaluated at the previously determined extremal value $w_0$) correction that stems from the spin-dependent interactions between quarks. The leading contribution from the hyperfine interaction \cite{Eichten:1980mw,Gromes:1984ma} reads
\be
\Delta M=\zeta_{\rm HF}|\Psi(0)|^2\frac{4\pi \gamma}{3\mu_1\mu_2}\left(S(S+1)-\frac32\right),
\label{dMHF}
\ee
where $S=0,1$ is the total spin and, according to Eq.~\eqref{GaussPsi},
\be
|\Psi(0)|^2=\left(\frac{w_0}{\pi}\right)^{3/2}.
\label{Psi0}
\ee
Then the sought mass of the state is found as
\be
M=M_0(w_0)+\Delta M.
\ee
The correcting factor $\zeta_{\rm HF}$ introduced in Eq.~\eqref{dMHF} is set to unity for diquarks and is fitted to the hyperfine splittings in heavy--light mesons, as specified in Eq.~\eqref{splits} below and explained in detail in the text around it.

Thus, the outlined procedure for solving the eigenstate problem for the Hamiltonian in Eq.~\eqref{H} with the running strong coupling constant $\alpha_s$ and supplied with the spin-dependent correction in Eq.~\eqref{dMHF} can be summarised as
\be
\mbox{Solution}[[M,q]]=F[m_1, m_2,C,\zeta_{\rm HF},c,S],
\label{sol}
\ee
where the arguments in square brackets on the right-hand side are the parameters used as input, while the arguments in double square brackets on the left-hand side are the results of the computation regarded as the output. The numerical values of the factors $c$ and $C$, defined in  Eq.~\eqref{cC}, are specified in Eqs.~\eqref{sigma} for a quark--antiquark meson and a diquark--antidiquark tetraquark and in Eq.~\eqref{tildesigma} for a diquark, respectively.

Finally, we comment on a quark-flavour-dependent constant $C_0$ typically added to the potential in Eq.~\eqref{Vr} and providing the overall shift of the spectrum.
In the QCD string model, this constant depends on the hadron’s quark content, with each valence quark contributing equally to the overall mass shift of hadrons with similar excitation energies---see, for example, Refs.~\cite{Simonov:2001iv,Kalashnikova:2001ig,Kalashnikova:2008qr}. Then we assume that
\be
C_0[QQ'\bar{q}\bar{q}']=C_0[Q\bar{q}]+C_0[Q'\bar{q}']
\label{C0equality}
\ee
and, therefore, the mass shift for a tetraquark can be obtained as sum of the shifts evaluated for the heavy--light mesons with the same quark content that form the nearest strong threshold to the studied tetraquark. In turn, the shifts for the relevant heavy--light mesons are determined by comparing their calculated masses with the experimental ones contained in the Review of Particle Physics~\cite{ParticleDataGroup:2026mpi}. The self-energy shifts are not included in the diquark masses because $C_0[QQ']$ and $C_0[\bar{q}\bar{q}']$ cannot be unambiguously determined from $C_0[Q\bar{q}]$ and $C_0[Q'\bar{q}']$, and there exist no experimental data for diquarks. For completeness we also evaluate and provide the energies of the $T_{QQ'}$ tetraquark states relative to the corresponding strong thresholds $(Q\bar{q})(Q'\bar{q'})$,
\be
E_{T_{QQ'}}=M_{T_{QQ'}}-M_{(Q\bar{q})(Q'\bar{q'})},
\label{EB}
\ee
in which the overall shift $C_0$ is out as per the relation in Eq.~\eqref{C0equality}. Thus, as a necessary next step, we address the masses of heavy--light mesons employing the same universal approach as introduced above.

\begin{table*}[ht!]
\caption{Masses and internal momenta of the heavy--light mesons returned by the procedure in Eq.~\eqref{sol} with the hyperfine interaction tuned to reproduce the splittings in Eq.~\eqref{splits}. The experimental masses are taken from the Review of Particle Physics~\cite{ParticleDataGroup:2026mpi}. For each nonstrange isospin doublet, the arithmetic mean of the charged and neutral masses is formed first and each mass is rounded then to the nearest MeV. The hyperfine splittings in Eq.~\eqref{splits} are differences of these rounded masses. The overall shifts $C_0$ are evaluated by reconciling the calculated masses with the physical ones.}
\label{tab:hl}
\begin{center}
\begin{ruledtabular}
\begin{tabular}{lcccccccc}
 & $D$ & $D^*$ & $D_s$ & $D_s^*$ & $B$ & $B^*$ & $B_s$ & $B_s^*$ \\
\hline
$m_{\rm calc}$, GeV & 2.196 & 2.338 & 2.202 & 2.346 & 5.315 & 5.360 & 5.319 & 5.367 \\
$q$, MeV & 553 & 553 & 557 & 557 & 620 & 620 & 625 & 625 \\
$m_{\rm exp}$, GeV & 1.867 & 2.009 & 1.968 & 2.112 & 5.280 & 5.325 & 5.367 & 5.415 \\
$C_0=m_{\rm exp}-m_{\rm calc}$, MeV & -329 & -329 & -234 & -234 & -35 & -35 & 48 & 48 \\
\end{tabular}
\end{ruledtabular}
\end{center}
\end{table*}

\subsection{The strong thresholds}
\label{sec:th}

A subtle point concerning heavy--light mesons that calls for clarification here is the hyperfine splittings in them. In Table~\ref{tab:hl}, we quote the physical masses of the relevant heavy--light mesons, so their hyperfine splittings are
\be
\begin{split}
&\Delta m_D=142~\mbox{MeV},\quad \Delta m_{D_s}=144~\mbox{MeV},\\
&\Delta m_B=45~\mbox{MeV},\quad \Delta m_{B_s}=48~\mbox{MeV},
\label{splits}
\end{split}
\ee
These input splittings are obtained by subtracting the masses rounded to the nearest MeV after isospin averaging, where applicable.

In heavy quark effective theory (HQET)---see, for example, the classical book \cite{Manohar:2000dt} and references therein---the mass of such a meson can be expanded in inverse powers of $m_Q$ as
\be
m_{hl}=m_Q+\bar{\Lambda}-\frac{1}{2m_Q}(\lambda_1+d_H\lambda_2)+{\cal O}\left(1/m_Q^2\right).
\label{mH}
\ee
The coefficient $d_H$ describes the hyperfine splitting,
\be
d_H=-4(\veS_q\cdot\veS_Q)=3-2S(S+1),
\ee
with $\veS_q$, $\veS_Q$, and $\veS=\veS_q+\veS_Q$ denoting the spins of the light and heavy quarks and the total spin, respectively,
\be
d_H=\left\{
\begin{array}{ll}
+3,&\mbox{for states with $J^P=0^-$},\\[1mm]
-1,&\mbox{for states with $J^P=1^-$}.
\end{array}
\right.
\label{dH}
\ee

For a fixed light-quark flavour, the nonperturbative
parameters $\bar{\Lambda}$ and $\lambda_1$ are independent
of the heavy-quark mass at leading order in HQET.
The chromomagnetic parameter $\lambda_2$, including its
short-distance coefficient, has a logarithmic dependence
on the heavy-quark mass and encodes nonperturbative
light-quark and gluon dynamics. Chiral corrections to
heavy--light meson properties are discussed, for example,
in Ref.~\cite{Casalbuoni:1996pg}. More generally, the
interplay between chiral symmetry and hyperfine
interactions across the light- and heavy-meson sectors
is illustrated in Ref.~\cite{Llanes-Estrada:2004edu}.
Consequently, identifying the physical heavy--light
hyperfine splitting in Eq.~\eqref{dMHF} solely with the leading contribution from one-gluon exchange
is not justified.
Even in heavy quarkonia, which contain no light valence quarks, hyperfine splittings receive radiative and scale-dependent corrections beyond the leading interaction derived in Refs.~\cite{Eichten:1980mw,Gromes:1984ma}---see, for example,
Refs.~\cite{Recksiegel:2003fm,Penin:2004xi,
Badalian:2009cx,Badalian:2010uj}.
For the pragmatic purposes of the present calculation,
we therefore introduce a phenomenological factor
$\zeta_{\rm HF}$ in Eq.~\eqref{dMHF} and, for each pair of heavy--light mesons, $D_{(s)}$-$D_{(s)}^*$ and $B_{(s)}$-$B_{(s)}^*$, determine $\zeta_{\rm HF}$ from their known hyperfine splitting quoted in Eq.~\eqref{splits}. To this end
we employ the method described in the previous subsection to evaluate the masses of the heavy--light $D_{(s)}^{(*)}$ and $B_{(s)}^{(*)}$ mesons as
\be
\begin{split}
&m_{D_{(s)}}=F\left[m_q,m_c,\frac43,\zeta_{\rm HF}(D_{(s)}),1,0\right][[1]],\\
&m_{D_{(s)}^*}=F\left[m_q,m_c,\frac43,\zeta_{\rm HF}(D_{(s)}),1,1\right][[1]],\\
&m_{B_{(s)}}=F\left[m_q,m_b,\frac43,\zeta_{\rm HF}(B_{(s)}),1,0\right][[1]],\\
&m_{B_{(s)}^*}=F\left[m_q,m_b,\frac43,\zeta_{\rm HF}(B_{(s)}),1,1\right][[1]],
\label{mhl}
\end{split}
\ee
where $m_q$ is equal to $m_l$ or $m_s$ for the nonstrange and strange mesons, respectively, $[[1]]$ indicates the first component of the output in Eq.~\eqref{sol}, and the relevant values of the parameters are taken from Table~\ref{tab:param}. Then, for each pair of mesons, the parameter $\zeta_{\rm HF}$ is determined from the requirement that the spin splittings $\Delta m_{D_{(s)}}=m_{D_{(s)}^*}-m_{D_{(s)}}$ and $\Delta m_{B_{(s)}}=m_{B_{(s)}^*}-m_{B_{(s)}}$ deduced from Eq.~\eqref{mhl} take the values quoted in Eq.~\eqref{splits}. This yields
\be
\begin{split}
&\zeta_{\rm HF}(D)\approx 1.24,\quad
\zeta_{\rm HF}(D_s)\approx 1.26,\\
&\zeta_{\rm HF}(B)\approx 0.88,\quad
\zeta_{\rm HF}(B_s)\approx 0.93.
\end{split}
\label{zetas}
\ee

For each meson, we then evaluate its mass as given in Eq.~\eqref{mhl} employing the respective coefficient $\zeta_{\rm HF}$ in Eq.~\eqref{zetas} and, by tuning the shift parameter $C_0$, reconcile this mass with the physical one quoted in Table~\ref{tab:hl}. The obtained values of $C_0$ are also listed in this table.

\subsection{Uncertainty estimate}
\label{sec:err}

Since no statistical fit is performed in this study, the
uncertainties quantified below describe model sensitivity rather than statistical confidence intervals. We first estimate the error associated with the combined einbein-plus-Gaussian approximation introduced in Subsect.~\ref{sec:Sch}. Since this formalism is intrinsically a variational approach, its accuracy can be assessed by comparing the approximate solution with the known exact one. For this purpose we employ suitable auxiliary confinement-only problems. In particular, for a three-quark baryon, the reference centre-of-mass Hamiltonian is taken in the form
\be
H_{\rm test}^{(3)}=\sum_{i=1}^3\sqrt{{\bm p}_i^2+m_i^2}+\sigma_f L_Y, \qquad \sum_{i=1}^{3}\bm p_i=0,
\label{H3}
\ee
where $L_Y$ is the minimum total string length as explained in Sect.~\ref{sec:string}. We consider equal-mass baryons, so all $m$'s in the latter equation are either $m_Q$'s (with $Q=c,b$) or $m_l$'s ($l=u,d$). For a heavy--light meson, we use
\be
H_{\rm test}^{(2)}=\sqrt{{\bm p}^2+m_Q^2}+\sqrt{{\bm p}^2+m_l^2}+\sigma_f r,
\label{H2}
\ee
and the calculation below will be performed for $Q=c$ as a representative example.
The quark masses and the string tension are taken from Table~\ref{tab:param}. Coulomb interactions, spin-dependent terms, and additive mass shifts are omitted.
The target quantity is the excitation energy of the studied hadron defined as $M_{QQQ}-3m_Q$ or $M_{lll}-3m_l$ for the baryons and $M_{Q\bar{l}}-m_Q-m_l$ for the meson. The numerical reference eigenvalues regarded as ``exact'' are obtained by diagonalising the above relativistic Hamiltonians in large Gaussian bases. For the baryon,
correlated Gaussians symmetrised under permutations of the three quarks are used. For the meson, an expansion in radial Gaussians is employed. Convergence is checked by varying the basis size and its range parameters. Thus, these reference calculations do not employ the einbein technique and are not restricted to the single Gaussian used detailed in Sect.~\ref{sec:string} and employed
in the approximate calculation here. To quantify the effect we define
\be
\delta=\frac{M_{\rm approx}-M_{\rm exact}}
{M_{\rm exact}-\sum_i m_i},
\label{delta}
\ee
and the obtained results of the benchmark calculations,
\be
\begin{split}
&\delta[ccc]=1.2\%,\quad \delta[bbb]=0.6\%,\\ &\delta[lll]=5.3\%,\quad \delta[c\bar{l}]=4.5\%,
\end{split}
\ee
suggest characteristic relative errors
of order 1\% for heavy systems and 5\% for light and
heavy--light ones. It should be noted, however, that the errors in the diquark, tetraquark, and two-meson threshold positions are not independent and a partial cancellation between them is expected in the tetraquark energy measured from the two-meson threshold as detailed in Eq.~\eqref{EB}. We model these errors by a common correlated deformation and proceed in steps. First, we propagate the estimated uncertainties to heavy and light diquarks to assign
\be
f_{QQ'}=0.01,\quad f_{\bar{q}\bar{q}'}=f_{HL}=0.05
\ee
and define the mass shift scales
\be
\begin{split}
b_{QQ'}&=f_{QQ'}\left|m_{QQ'}-m_Q-m_{Q'}\right|,\\
b_{\bar{q}\bar{q}'}&=f_{\bar{q}\bar{q}'}\left|m_{\bar{q}\bar{q}'}-m_q-m_{q'}\right|.
\end{split}
\ee
Second, we introduce a common dimensionless parameter $\eta$ and define
\be
\begin{split}
m_{QQ'}(\eta)&=m_{QQ'}-\eta b_{QQ'},\\
m_{\bar{q}\bar{q}'}(\eta)&=m_{\bar{q}\bar{q}'}-\eta b_{\bar{q}\bar{q}'}.
\end{split}
\ee
For every $\eta$, the tetraquark functional is minimised anew with the above shifted input masses. The resulting tetraquark and threshold masses are defined as
\be
\begin{split}
M_{T_{QQ'}}(\eta)
&=\mathcal{M}\!\left[m_{QQ'}(\eta),m_{\bar{q}\bar{q}'}(\eta)\right]-\eta f_{HL}\varepsilon_T,\\
M_{\rm th}(\eta)&=M_{\rm th}(0)-\eta f_{HL}(\varepsilon_1+\varepsilon_2),
\end{split}
\ee
where $\mathcal{M}$ denotes the minimised tetraquark mass, $\varepsilon_T=M_{T_{QQ'}}(0)-m_{QQ'}-m_{\bar{q}\bar{q}'}$, and $\varepsilon_i=\avgbar{M}_i-m_{Q_i}-m_{q_i}$, with $\avgbar{M}_i=(M_{P_i}+3M_{V_i})/4$ for the spin-average mass of the pseudoscalar and vector heavy-light mesons. All excitation energies in these corrections are evaluated through the unperturbed calculations, and the model parameters and hyperfine
splittings remain fixed through them.
Finally, we determine the first contribution to the model uncertainty of the tetraquark energy as
\be
(\Delta E_{T_{QQ'}})_1=\max_{|\eta|\leqslant 1}
\left|E_{T_{QQ'}}(\eta)-E_{T_{QQ'}}(0)\right|,
\ee
where, in analogy with Eq.~\eqref{EB},
\be
E_{T_{QQ'}}(\eta)=M_{T_{QQ'}}(\eta)-M_{(Q\bar{q})(Q'\bar{q'})}(\eta).
\ee
Thus the uncertainty $(\Delta E_{T_{QQ'}})_1$ quantifies the sensitivity of the predicted energy $E_{T_{QQ'}}$ to
the correlated deformation specified above.

The second source of the model error of the predictions that we quantify is related to the uncertainty in the definition of the strong coupling constant as explained in Subsect.~\ref{sec:Sch}. Here we remind the reader that the nonperturbative parameter $\Lambda$ in the formula in Eq.~\eqref{alphaSrun} was chosen to provide equal deviations of the blue points from the black curve in Fig.~\ref{fig:alphaS}. This common deviation constitutes 1.7\% and 2.2\% of the input values corresponding to the blue dots. Thus both points lie inside the 3\% relative band shown in red in Fig.~\ref{fig:alphaS}, which is conservatively adopted as the uncertainty in the definition of the strong coupling constant.
Then, to estimate the related uncertainty of the predicted tetraquark energy, we allow for a 3\% variation of $\alpha_s(q^2)$ around its central value in Eq.~\eqref{alphaSrun} and repeat the entire calculation at fixed $\Lambda$, re-tuning the meson hyperfine factors to the input splittings and the shifts $C_0$ to the same physical masses, to find the resulting deviation of the tetraquark energy in Eq.~\eqref{EB} from its central value. The larger deviation of the two, denoted as $(\Delta  E_{T_{QQ'}})_2$, is then regarded as the second contribution to the total model uncertainty of the result.

Finally, the results in Eq.~\eqref{zetas} suggest that correcting factor $\zeta_{\rm HF}$ can experience variation up to around 25\%. We therefore independently vary this factor for both the heavy and light diquarks within the interval $[0.75,1.25]$, re-minimise the tetraquark functional for each pair while keeping the meson calibration fixed, and regard the maximum absolute deviation from the central value, $(\Delta  E_{T_{QQ'}})_3$, as the hyperfine interaction uncertainty.

The three errors considered above are assumed to be uncorrelated and, therefore, are added in quadrature. This gives
\be
\Delta E_{T_{QQ'}}=\sqrt{\sum_{n=1}^3(\Delta E_{T_{QQ'}})_n^2},
\ee
which will be used below to estimate the total uncertainty of the tetraquark energy defined in Eq.~\eqref{EB}.

\begin{table}[ht!]
\caption{Parameters of the diquarks and antidiquarks returned by the procedure in Eq.~\eqref{sol}. The subscript indicates the total spin of the pair.}\label{tab:tetra}
\begin{center}
\begin{ruledtabular}
\begin{tabular}{lccccccc}
 & $(\bar l\bar l)_0$ & $(\bar l\bar l)_1$ & $(\bar l\bar s)_0$ & $(cc)_1$ & $(bc)_1$ & $(bc)_0$ & $(bb)_1$ \\
\hline
$m$, GeV & 0.945 & 1.059 & 0.961 & 3.612 & 6.636 & 6.622 & 9.621 \\
$q$, MeV & 319 & 319 & 322 & 625 & 735 & 735 & 951 \\
\end{tabular}
\end{ruledtabular}
\end{center}
\end{table}

\subsection{Results and discussion}

With the method fully specified and the parameters determined, we are in a position to employ the QCD string model to evaluate the masses of compact doubly heavy tetraquarks and their energies relative to the corresponding two-meson thresholds, as detailed in Eq.~\eqref{EB}.
We start from the relevant heavy diquark and light antidiquark systems and calculate their masses and typical momenta as
\be
\begin{split}
&m_{(QQ')}=F\left[m_Q,m_{Q'},\frac23,1,\frac34,S_{QQ'}\right][[1]],\\
&m_{(\bar{q}\bar{q}')}=F\left[m_q,m_{q'},\frac23,1,\frac34,S_{\bar{q}\bar{q}'}\right][[1]],
\label{ms}
\end{split}
\ee
and
\be
\begin{split}
&q_{(QQ')}=F\left[m_Q,m_{Q'},\frac23,1,\frac34,S_{QQ'}\right][[2]],\\
&q_{(\bar{q}\bar{q}')}=F\left[m_q,m_{q'},\frac23,1,\frac34,S_{\bar{q}\bar{q}'}\right][[2]],
\label{qs}
\end{split}
\ee
respectively. Here $S_{QQ'}$ and $S_{\bar{q}\bar{q}'}$ are the total spins of the heavy diquark and light antidiquark, respectively. For $Q=Q'$, the Pauli exclusion principle forbids $S_{QQ}=0$, so we stick to $S_{cc}=S_{bb}=1$. However, for $Q\neq Q'$, both options are allowed, so we consider two different tetraquarks, $T_{bc}$ and $T_{bc}'$, with $\{S_{bc}=1,S_{\bar{q}\bar{q}'}=0\}$ and
$\{S_{bc}=0,S_{\bar{q}\bar{q}'}=1\}$, respectively.
For the nonstrange states studied here, these configurations have isospin $I=0$ and 1, respectively, as required by the Pauli principle for the light antiquarks in an $S$-wave colour-triplet state. The numerical values obtained for the diquark parameters are listed in Table~\ref{tab:tetra}.

Finally, the masses of the doubly heavy tetraquark states are evaluated as
\be
\begin{split}
M_{T_{QQ'}}&=F\left[m_{(QQ')},m_{(\bar{q}\bar{q}')},\frac43,0,1,J\right][[1]]\\
&\hspace*{0.3\columnwidth}+C_0[Q\bar{q}]+C_0[Q'\bar{q}'],
\label{MTs}
\end{split}
\ee
where $J$ is the total tetraquark spin and the relevant shifts $C_0$ are taken from Table~\ref{tab:hl}. For the states containing a scalar diquark or antidiquark, $J=1$ results from coupling a spin-1 cluster to a spin-0 cluster. Then the hyperfine correction to the tetraquark mass vanishes, ensured by explicitly setting $\zeta_{\rm HF}=0$ in Eq.~\eqref{MTs}.

As mentioned above, the Pauli principle firmly constrains the spin of the $bb$ diquark in the antitriplet colour state $\bar{\mathbf 3}_c$ to $S_{bb}=1$. Meanwhile, the light antidiquark has more freedom due to the isospin, so it may be not only in the scalar--isoscalar state but also in the vector--isovector one.
Then, in addition to the isoscalar tetraquark $T_{bb}$, the isovector $bb\bar{l}\bar{l}$ sector may be populated with further compact tetraquark states. In this case, the spin coupling of $S_{bb}=1$ with $S_{\bar{l}\bar{l}}=1$ may generate an $I=1$, $J^+$ multiplet with $J=0,1,2$.
To address these states in the QCD string model we first notice that the splittings within the above multiplet are governed by the hyperfine interaction between the diquarks,
\be
H_{SS}=\kappa_{d\bar d}\, {\bm S}_{bb}\cdot{\bm S}_{\bar{l}\bar{l}},
\label{HSS}
\ee
but a microscopic derivation of the strength parameter $\kappa_{d\bar d}$ lies beyond the scope of the present work. Meanwhile, the spectrum obtained in Ref.~\cite{Liu:2023vrk} is consistent with a small positive coefficient $\kappa_{d\bar d}\simeq4$~MeV. Likewise, the spin--spin interaction between diquarks is sometimes neglected altogether \cite{Maiani:2014aja}. Thus, for an exploratory study here, we neglect the contribution of the interaction in Eq.~\eqref{HSS}, so the three states with different $J$'s are degenerate. For definiteness we
denote $T_{bb}^{I=1}$ the member of the multiplet with $J=1$. We apply to it the same general formula in Eq.~\eqref{MTs}.

\begin{table}[t!]
\caption{The predicted masses and energies of various tetraquark systems with respect to the relevant two-meson thresholds; see Table~\ref{tab:hl} for the masses of the heavy--light mesons used to determine the positions of suc hthresholds. Given the nearly equal values of the $B_sB^*$ and $BB_s^*$ thresholds, we define the binding energy of $T_{bbs}$ relative to the averaged value, $M(\avgbar{\rule{0pt}{1.8ex}B_sB^*})=\frac12[M(B_sB^*)+M(BB_s^*)]$.
The isovector $T_{bb}^{I=1}$ entry denotes the $J=1$ member of the degenerate three-state multiplet with the intercluster spin--spin interactions omitted. The tetraquark masses are obtained by adding fixed physical threshold masses to the threshold-relative energies; their uncertainties are therefore identical to those of the corresponding energies. For completeness we also quote the interdiquark momenta $q$ here.}\label{tab:res}
\begin{center}
\begin{ruledtabular}
\begin{tabular}{lcccr}
State & $M_{T_{QQ'}}$, GeV & $q$, MeV & Threshold & $E_{T_{QQ'}}$, MeV \\
\hline
$T_{cc}$ & $4.017\pm0.026$ & 777 & $DD^*$ & $141\pm26$ \\
\multirow{2}{*}{$T_{bc}$} & \multirow{2}{*}{$7.295\pm0.026$} & \multirow{2}{*}{826} & $DB^*$ & $103\pm26$ \\
 &  &  & $BD^*$ & $6\pm26$ \\
\multirow{2}{*}{$T_{bc}'$} & \multirow{2}{*}{$7.368\pm0.017$} & \multirow{2}{*}{851} & $DB^*$ & $176\pm17$ \\
 &  &  & $BD^*$ & $79\pm17$ \\
$T_{bb}$ & $10.558\pm0.025$ & 849 & $BB^*$ & $-47\pm25$ \\
$T_{bbs}$ & $10.652\pm0.024$ & 852 & $\avgbar{\rule{0pt}{1.8ex}B_sB^*}$ & $-42\pm24$ \\
$T_{bb}^{I=1}$ & $10.644\pm0.015$ & 875 & $BB^*$ & $39\pm15$ \\
\end{tabular}
\end{ruledtabular}
\end{center}
\end{table}

The obtained tetraquark masses are used then in the relation in Eq.~\eqref{EB}, and the resulting predictions, including uncertainties evaluated as detailed in Subsect.~\ref{sec:err}, are summarised in Table~\ref{tab:res}. We discuss them in some detail below.
We begin from the compact tetraquark $T_{cc}$ predicted by the quark model to lie in the spectrum significantly higher than the state experimentally observed very near the $DD^*$ threshold.
It should not come as a surprise, however, since proceeding beyond the scope of the generic quark model and the inclusion of the two-hadron channel $DD^*$ into the scheme is necessary to capture the properties of the physical state. The relevance of the two-meson configurations for the near-threshold doubly charmed tetraquark is also stressed in the respective lattice-QCD works \cite{Lyu:2023xro,Padmanath:2022cvl,Chen:2022vpo,Collins:2024sfi}.
A large, $\simeq 140$~MeV, difference in masses between the predicted compact tetraquark $T_{cc}$ and the physical state $T_{cc}^+(3875)$ is compatible with a predominantly molecular interpretation for the latter.

Next we come to the doubly heavy compact tetraquarks $T_{bc}$. Its lattice-QCD studies have so far led to somewhat contrasting conclusions. The first direct calculations found evidence for an isoscalar $J^P=1^+$ state lying in the range of approximately 15-61~MeV below the corresponding two-meson threshold~\cite{Francis:2018jyb}. A subsequent study employing an enlarged operator basis, including nonlocal two-meson interpolators, found the lowest $0^+$ and $1^+$ energy levels to be consistent with the corresponding two-meson thresholds and therefore no clear evidence for a bound $T_{bc}$ state, although a shallow bound state could not be excluded~\cite{Meinel:2022lzo}. More recent lattice calculations again favour strong attraction in the isoscalar $bc\bar u\bar d$ channels, but differ significantly in the resulting binding energies. A variational calculation employing both two-meson and diquark--antidiquark interpolating operators found an isoscalar $J^P=1^+$ state with a binding energy of about 43~MeV~\cite{Padmanath:2023rdu}. A related study of the $J^P=0^+$ channel based on $D\bar B$ scattering found a subthreshold pole corresponding to a binding energy of about 39~MeV~\cite{Radhakrishnan:2024ihu}. In contrast, a finite-volume scattering analysis using the L{\"u}scher formalism found poles much closer to the $B\bar D$ and $B^*\bar D$ thresholds, corresponding to binding energies of only a few MeV or less; within the uncertainties, the distinction between shallow bound and virtual states is not always unambiguous~\cite{Alexandrou:2023cqg}. Indications of broad resonances above threshold were also reported in the latter study. Thus, while lattice calculations consistently point to attraction in the isoscalar $bc\bar u\bar d$ system, the existence and particularly the binding energy of the $T_{bc}$ as a bound state remain sensitive to the basis of the interpolating operators, the treatment of two-meson states, and the finite-volume scattering analysis. The lattice evidence for $T_{bc}$ is therefore presently less uniform than that for the more deeply bound $T_{bb}$ system. The calculation performed in this work suggests that a compact quark model state with $J^P=1^+$ lies approximately 6~MeV above the $BD^*$ threshold and 103~MeV above the lower $DB^*$ threshold. Proximity to the upper threshold therefore does not imply stability against strong decay to the lower channel. In such a case a nontrivial interplay between quark and hadronic dynamics may occur, as discussed, for example, in Refs.~\cite{Baru:2010ww,Hanhart:2011jz,Guo:2016bjq}. For a recent study of the $T_{bc}$ within the effective field theory framework see Ref.~\cite{Abolnikov:2026sik}. The predicted tertaquark $T_{bc}'$ lies in the spectrum approximately 70~MeV higher than $T_{bc}$, so we do not dwell on its properties here.

Then we discuss the predictions for the doubly heavy tetraquarks with $J^P=1^+$ containing two bottom quarks.
For the $T_{bb}$ we obtain a binding energy relative to the $BB^*$ threshold around $-47$~MeV, as quoted in Table~\ref{tab:res}. While the situation with the lattice-QCD studies of this state is far from settled and very different predictions can be found in the literature, as collected in Table~\ref{tab:literatureTbb} and visualised in Fig.~\ref{fig:distribution}, the most recent lattice works favour a moderately bound state lying around 60-80~MeV below the $BB^*$ threshold \cite{Vujmilovic:2025czt,Hoffmann:2026mcz}. In Ref.~\cite{Stump:2026ysw}, the value of $-55$~MeV is reported for the $T_{bb}$ binding energy. We, therefore, conclude on a qualitative compatibility between the prediction of the QCD string model and the most recent lattice studies of the $T_{bb}$. However, for a reliable comparison, extrapolation to the physical pion mass needs to be performed first from 290~MeV in Ref.~\cite{Vujmilovic:2025czt} and from 420~MeV in Ref.~\cite{Stump:2026ysw}.
We notice also that the ratio
\be
q_{[bb]}:q_{[\bar{l}\bar{l}]}\approx 3.0,
\ee
readily deduced from Table~\ref{tab:tetra}, is numerically close to the value 2.9 for the ratio of the
light- to heavy-sector charge radii of the tetraquark
extracted in the lattice work in Ref.~\cite{Vujmilovic:2025czt}. Although the authors deal with the charge radius $\sqrt{\braket{r_C^2}}$ and the present work employs a different estimate of the system size, this qualitative agreement is remarkable. In the meantime, it should be noted that the external photon couples to the charge distribution of the tetraquark, which is dominated by the light diquark subsystem. Consequently, the result of Ref.~\cite{Vujmilovic:2025czt} that $\sqrt{\braket{r_C^2[T_{bb}]}}\simeq \sqrt{\braket{r_C^2[\bar{u}\bar{d}]}}$ (see also Fig.~1(b) in the cited work) looks natural but cannot be deduced from the corresponding momenta presented in Table~\ref{tab:tetra}.

As was mentioned above, a remarkable feature of the QCD string model is a relatively weak dependence of the predicted binding energy on the masses of the light quarks. There are two main reasons for this weak dependence. On the one hand, within the employed einbein field formalism, the effective (``constituent'') mass of the light quark is determined by the parameter $\mu$, whose dominant contribution $\sim\sqrt{\sigma_f}$ originates from the interaction---see Eq.~\eqref{mu12}. In addition, the leading dependence on the quark masses largely cancels in the difference defined in Eq.~\eqref{EB}. In particular, the predicted binding energy of the $T_{bb}$ strange partner $T_{bbs}$, with quark content $bb\bar l\bar s$ and quantum numbers $I(J^P)=1/2(1^+)$, appears to be smaller in magnitude only by about 6~MeV than that of the $T_{bb}$. So far, the $T_{bbs}$ has been investigated in several lattice-QCD calculations. The study in Ref.~\cite{Francis:2016hui} found a bound state lying $98(7)$ MeV below the $B_sB^*$ threshold. Subsequent calculations confirmed the existence of binding, although generally with smaller central values. In particular, a lattice-NRQCD calculation with nonperturbatively tuned coefficients in Ref.~\cite{Hudspith:2023loy} obtained a binding energy of $-46.4(12.3)$ MeV. A more recent analysis of Ref.~\cite{Alexandrou:2024iwi} yielded
$-30\pm3\,{}^{+11}_{-31}$~MeV.
An improved analysis of the doubly bottom flavour antitriplet in Ref.~\cite{Colquhoun:2024jzh}, using extended sink operators and additional larger-volume ensembles, obtained a binding energy of $-47(8)$ MeV. Thus, while the early lattice calculation suggested deep  binding around $-100$ MeV, the more recent calculations consistently favour a smaller binding of approximately $-(30$--50) MeV. The predicted binding energy of $T_{bbs}$ qualitatively agrees with these recent lattice results. However, the small difference between the $T_{bb}$ and $T_{bbs}$ binding energies obtained in our model contrasts with the substantially larger differences between the central values reported within the same lattice calculations.
This issue deserves further investigation.

Finally, the prediction of the QCD string model for the energy of the $I=1$ double-bottom tetraquark $T_{bb}^{I=1}$ relative to the $BB^*$ threshold is approximately 39~MeV. Therefore, the predicted isovector tetraquark is substantially less bound than the isoscalar $T_{bb}$ and resides above the $BB^*$ threshold. Then the coupling of $T_{bb}^{I=1}$ to this $S$-wave hadronic channel must be essential for the determination of the pole position of the physical state. In Ref.~\cite{Liu:2023vrk}, the masses of the sibling isovector double-bottom tetraquarks are split by only a few MeV and predicted to lie approximately 100~MeV below the $BB^*$ threshold. In the meantime, no deeply bound isovector states were found in Ref.~\cite{Yang:2019itm}. A more recent calculation in Ref.~\cite{Wu:2024zbx} likewise finds no bound state in the isovector $bb\bar{l}\bar{l}$ sector but predicts several compact $J^+$ resonances with $J=0,1,2$. Thus, the situation with the isovector partners of $T_{bb}$ is controversial and needs further exploration.

\section{Conclusions}
\label{sec:conclusions}

In this work, we employed the QCD string model to evaluate the masses of the doubly heavy compact tetraquarks. The model has a long history in hadronic physics and is celebrated for its simplicity and physical transparency. An essential prerequisite for the present calculation is the set of the input model parameters adopted from the earlier analysis of ordinary heavy--light mesons and heavy quarkonia. The employed momentum dependence of the running strong coupling constant is calibrated and exhibits freezing behaviour in the small-momentum limit. In the meantime, the most troublesome drawback of the nature of this model is that it cannot incorporate the mixing of different multiquark configurations. It becomes an obstacle in studies of the systems containing four or more quarks. Therefore, additional input is required to identify the configuration that provides the dominant contribution. The calculations in the present work rely on the assumption that the doubly heavy tetraquark $T_{QQ'}$ with $Q=Q'$ is composed of a compact heavy diquark $(QQ)$ in a colour-antitriplet configuration with the total spin 1, and a light antidiquark $(\bar{q}\bar{q}')$ in a color-triplet configuration with the total spin 0. Such clustering is supported by lattice-QCD calculation for the $T_{bb}$, while for other considered tetraquarks it is adopted as a plausible assumption.
In addition, an exploratory study is provided for an isovector doubly bottom tetraquark containing a light antidiquark $(\bar{l}\bar{l})$ with the total spin 1.
For $Q \neq Q'$ further options of the tetraquark composition are also considered, yet under the same assumption of the diquark--antidiquark clusterisation.

The QCD string model predicts the compact double-charm tetraquark to lie about 141~MeV above the $DD^*$ threshold, which is consistent with the noncompact (molecular) interpretation of the $T_{cc}^+(3875)$ state observed experimentally by the LHCb collaboration at the $DD^*$ threshold. This conclusion aligns well with multiple theoretical and lattice-QCD claims that the $DD^*$ dynamics plays a dominant role in the formation of this exotic state.

On the contrary, the model predicts the $T_{cc}$'s heavy-flavour partner $T_{bb}$ to reside approximately 47~MeV below the $BB^*$ threshold. Although there is no general consensus between multiple model and lattice-QCD calculations on the mass of this state, several most recent lattice works report the $T_{bb}$ binding energy relative to the $BB^*$ threshold in the same energy range where it is put by the QCD string model. Given a weak dependence of the tetraquark binding energy on the masses of the light quarks, the QCD string model predicts a $T_{bbs}$ state with a similar binding energy ($-42$~MeV for the central value) relative to the averaged $B_sB^*$-$BB_s^*$ threshold. Again, this prediction aligns well with the results of recent lattice-QCD calculations for this state.

For $Q=b$ and $Q'=c$, the tetraquark $T_{bc}$ is predicted to lie near the $BD^*$ threshold (with both positions below and above it allowed within uncertainty) and around 100~MeV above the lower $DB^*$ threshold.
Then, the effect of coupling of this state to the hadronic channels is expected to play an essential role for establishing its nature and no firm conclusions can be deduced concerning the physical state position in the spectrum solely on the basis of the quark model calculations above. Since, for $Q\neq Q'$, the Pauli principle is not operative within the heavy diquark, an additional allowed configuration, with $S_{bc}=0$ and $S_{\bar{l}\bar{l}}=1$, was also investigated and found approximately 70~MeV less bound than the above $T_{bc}$ with $S_{bc}=1$ and $S_{\bar{l}\bar{l}}=0$.

Finally, an exploratory study of the isovector partners of the $T_{bb}$ tetraquark with $J^P=0^+,1^+,2^+$ was performed neglecting the hyperfine interaction between the diquarks. In this case, the three partners become degenerate in mass, and their common energy relative to the $BB^*$ threshold was evaluated to be about 40~MeV. Then, similarly to the case of the $T_{bc}$ above, a strong effect from the coupling of the compact tetraquark with $J^P=1^+$ to the $S$-wave $BB^*$ channel is naturally anticipated. Conclusions concerning this isovector $T_{bb}$ partner found in the literature look controversial, so the situation is far from settled and additional studies are necessary.

There is only little hope that doubly heavy tetraquarks with two bottom quarks will be studied experimentally in the foreseeable future, so further first-principle information on them is likely to arrive from improved lattice calculations. Meanwhile, there are good reasons to believe that the $T_{bc}$ state(s) could be searched for, and potentially observed, at the LHC, so future experimental studies at CERN may bring new surprises.

\begin{acknowledgments}
ChatGPT 6.1 Sol agent was partially used for language polishing, chart creation, cross-checking, code refining, and literature verifications employing hep-mcp package from the \texttt{Nullius} harness framework~\cite{nullius}. The author is grateful to Feng-Kun Guo for providing access to this package. This work is supported by Deutsche Forschungsgemeinschaft (Project No. 576422137) and partially by CAS President’s International Fellowship Initiative (PIFI) (Grant No.~2024PVA0004\_Y1).
\end{acknowledgments}

\bibliography{refs}

\end{document}